\documentclass[letterpaper,twocolumn,10pt]{article}
\usepackage{usenix}
\usepackage{xspace}
\usepackage{url}
\usepackage{comment}

\usepackage{amsmath,amsfonts}
\usepackage{graphicx}
\usepackage{textcomp}
\PassOptionsToClass{hyphens}{url}
\usepackage{enumitem}

\usepackage{soul}
\usepackage[]{xcolor}
\newcommand*\circled[1]{\tikz[baseline=(char.base)]{
            \node[shape=circle,fill,inner sep=.2pt] (char) {\textcolor{white}{#1}};}}
\usepackage{color, colortbl}
\usepackage{nicematrix}
\usepackage{multirow}

\usepackage{mathtools}
\usepackage{amsmath}
\usepackage[linesnumbered,boxed]{algorithm2e}
\usepackage{enumitem}
\usepackage[utf8]{inputenc}
\usepackage{amsfonts}
\usepackage{bm}

\usepackage{algpseudocode}
\usepackage{pifont}

\newcommand{\ignore}[1]{}

\usepackage{multirow,makecell,colortbl,nicematrix}

\definecolor{drawblue}{RGB}{204, 229, 255}
\definecolor{drawgray}{RGB}{230, 230, 230}

\definecolor{codegreen}{rgb}{0,0.6,0.6}
\definecolor{codegray}{rgb}{0.5,0.5,0.5}
\definecolor{DimGray}{rgb}{0.5,0.5,0.5}
\definecolor{codepurple}{rgb}{0.58,0,0.82}
\definecolor{backcolour}{rgb}{0.95,0.95,0.92}
\definecolor{backcolour2}{rgb}{0.97,0.97,0.96}
\definecolor{weborange}{RGB}{255,165,0}
\usepackage{colortbl}
\usepackage{listings}
\usepackage{caption}
\usepackage{xcolor}
\usepackage{nicematrix}
\usepackage{tabularx}
\usepackage{graphicx}
\usepackage{adjustbox}
\usepackage{multirow}

\SetCommentSty{mycommfont}

\lstdefinestyle{cppstyle}{
    language=C++,
    basicstyle=\ttfamily\bfseries\scriptsize,
    numbers=left,
    numberstyle=\tiny,
    numbersep=8pt,
    frame=tb,
    captionpos=b,
    breaklines=true,
    breakatwhitespace=false,
    showstringspaces=false,
    tabsize=4,
    linewidth=\linewidth,
    xleftmargin=2em, % keeps line numbers inside the width
    escapeinside={(*@}{@*)}, % optional for escaping to LaTeX
}

\lstdefinelanguage{customasm}{
  morekeywords={callq, lea, push, mov, ret, add, sub},
  sensitive=false,
  morecomment=[l]{\#},
  morestring=[b]",
}

\lstdefinestyle{mystyle}{
    language=C++,
    backgroundcolor=\color{backcolour2},   
    commentstyle=\color{codegreen},
    keywordstyle=\color{magenta},
    numberstyle=\tiny\color{black},
    stringstyle=\color{codepurple},
    basicstyle=\ttfamily\bfseries\scriptsize,
    numbers=left,
    numbersep=8pt,
    frame=tb,
    captionpos=b,
    breaklines=true,
    breakatwhitespace=false,
    showstringspaces=false,
    tabsize=2,
    linewidth=\linewidth,
    xleftmargin=2em, % keeps line numbers inside the width
    escapeinside={(*@}{@*)}, % optional for escaping to LaTeX           
}
\usepackage{tikz}
\usetikzlibrary{positioning}

\newcommand{\sys}{\textsc{cmacs}\xspace}
\AtBeginDocument{%
  }
\PassOptionsToPackage{superscript}{cite}

\begin{document}

\title{CMACS: Concrete Microarchitecture-Aware Cache Side-Channel Analysis Framework}
\author{Dao Xian Ding, Christopher Ryu, Fatemeh Arkannezhad, Nader Sehatbakhsh\\
 	 University of California, Los Angeles, CA, USA
  }

\maketitle

\begin{abstract}

Cache-based side channels continue to pose a major security risk in contemporary computer systems. Identifying these information leaks involves examining how software interacts with the underlying cache hierarchy. To this end, various static and dynamic analysis tools have been created. Existing approaches, however, face a fundamental tradeoff: static methods rely on abstract cache models that offer flexibility but often miss subtle microarchitectural effects, while dynamic, hardware-in-the-loop techniques provide higher fidelity but lack scalability and configurability across diverse or emerging architectures.

To address this gap, we present a microarchitecture-aware binary analysis framework for accurate and flexible cache side-channel leakage detection. Our approach systematically explores program execution paths while interfacing with a detailed, parameterizable microarchitectural model to capture fine-grained cache behaviors. This enables precise leakage analysis without sacrificing the ability to study a wide range of architectural configurations.
Our work makes two key contributions. First, we provide a systematic methodology to analyze how microarchitectural features, such as cache configurations and replacement policies, impact side-channel leakage. Second, we introduce the first framework that tightly integrates detailed microarchitectural modeling into binary analysis, bridging the gap between abstract static models and rigid hardware-driven approaches.
We evaluate our framework on seven OpenSSL cryptographic implementations across 12 microarchitectural configurations, demonstrating its ability to uncover nuanced leakage patterns missed by prior methods. To facilitate future research, we release our tool as open source: https://github.com/ssysarch/CMACS\footnote{Website: https://ssysarch.github.io/CMACS/}.
\end{abstract}

%\begin{IEEEkeywords}
%Security \& Privacy, Embedded Systems and IoT.%, 	Architecture \& System Design
%\end{IEEEkeywords}

\section{Introduction}\label{sec:intro}
Cache side channels~\cite{purnal2022double,saileshwar2021mirage,yarom2014flush+,liu2015last,lipp2016armageddon,rauscher2025systematic} remain a major attack vector in modern computing systems. Beyond hardware defenses that attempt to eliminate the root cause of such vulnerabilities~\cite{qureshi2018ceaser,saileshwar2021mirage,dessouky2020hybcache}, a critical complementary approach is the \emph{automated analysis of software} to detect potential leakage scenarios. Such analysis requires two key components: (i) a program or binary analysis engine (e.g., symbolic execution or fuzzing) to explore execution paths, and (ii) a leakage model to create the logs and identify side-channel vulnerabilities along those paths.

Compared to traditional binary analysis, the main challenge in side-channel analysis lies in designing a leakage model that simultaneously achieves accuracy, flexibility, and scalability~\cite{geimer2023systematic,jancar2022they}. Prior work broadly adopts two approaches. First, \emph{abstract models} approximate cache and processor behavior, enabling efficient and flexible exploration across configurations~\cite{doychev2015cacheaudit,wang2017cached,brotzman2019casym,guo2020exposing}. However, these models often miss subtle \emph{microarchitectural} effects, leading to inaccurate or incomplete leakage characterization. Second, \emph{hardware-in-the-loop} approaches leverage dynamic binary instrumentation (DBI) to capture real execution behavior~\cite{jiang2022cache,bao2021abacus,wichelmann2018microwalk,wichelmann2022microwalk}. While more accurate, they are limited to fixed hardware configurations, introduce the observer's effect, and lack fine-grained logging capabilities.

This fundamental tradeoff between \emph{flexibility} and \emph{accuracy} \textbf{limits} existing tools. In particular, current approaches are unable to systematically analyze how microarchitectural design choices impact leakage behavior, or to reason about software security across diverse or future hardware configurations.

% To address this gap, we present \textbf{\textit{\sys}}, the first microarchitecture-aware binary analysis framework for cache side-channel leakage detection. Our key insight is to tightly integrate a binary analysis engine with a detailed, parameterizable microarchitecture model, enabling precise yet configurable leakage analysis. \sys combines the fidelity of hardware-driven approaches with the flexibility of abstract models.

% Concretely, \sys integrates a newly designed binary analysis engine with the \textit{gem5} microarchitecture simulator~\cite{binkert2011gem5}. The engine generates program inputs to explore execution paths, while gem5 provides fine-grained microarchitectural traces under different configurations. We introduce a graph-based representation that merges execution paths and cache behaviors, enabling efficient identification of leakage patterns and precise mapping of vulnerabilities to program instructions. An overview is shown in Figure~\ref{fig:cca}.

% Building such a system raises significant scalability challenges, as detailed microarchitectural simulation is substantially slower than traditional abstract models. To address this important challenge, we develop new techniques that reduce analysis overhead while preserving accuracy. %(Section~\ref{sec:over} and \ref{sec:cmac}).

To address this fundamental gap, we present \textbf{\textit{\sys}}, the first \emph{microarchitecture-aware} binary analysis framework for cache side-channel leakage detection. Based on prior work, \sys is motivated by this research question: \emph{how can we systematically reason about side-channel leakage under realistic, parameterizable microarchitectural behaviors while retaining scalability?} 

Our key insight is that accurate leakage analysis requires elevating microarchitectural modeling to a first-class component of program analysis, rather than treating it as either an abstract approximation or a fixed black box. \sys operationalizes this insight by tightly coupling program path exploration with a detailed, configurable microarchitecture model. This co-design enables a new class of analyses that are both precise (capturing fine-grained hardware effects) and general (supporting diverse and even hypothetical hardware configurations), effectively bridging the long-standing gap between abstract and hardware-driven approaches.

\begin{figure}
	\centering
	\includegraphics[width=.7\columnwidth]{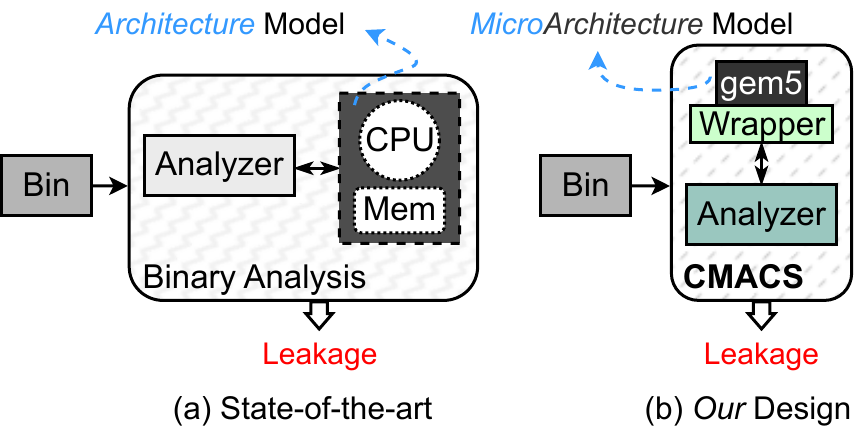}
	%\vspace{-3pt}
	\caption{Our design takes an application, generates concrete inputs, and then utilizes a \textit{microarchitecture} model (gem5) to create logs as opposed to abstract and/or rigid models used in prior work. A leakage report is created by analyzing these logs using a new analysis engine.}
    \label{fig:cca}
	%\vspace{-6pt}
\end{figure}

Concretely, \sys integrates a purpose-built binary analysis engine with the \textit{gem5} microarchitecture simulator~\cite{binkert2011gem5}. The analysis engine systematically explores program behaviors, while the microarchitecture model provides fine-grained, configuration-aware execution traces. To make this integration tractable and analytically meaningful, we introduce a novel graph-based representation that jointly encodes control-flow paths and cache behaviors. This representation enables efficient cross-execution comparison, exposes subtle leakage patterns, and allows precise attribution of vulnerabilities to specific program instructions. Moreover, realizing this framework introduces another key research challenge: reconciling the high fidelity of microarchitectural simulation with the scalability requirements of program analysis. Naively combining these components leads to prohibitive overheads. To address this, we develop a set of new techniques that reduce analysis cost while preserving fidelity, enabling practical exploration of large input spaces under detailed hardware models. An overview of \sys is presented in Figure~\ref{fig:cca}.

We evaluate \sys on seven OpenSSL cryptographic implementations across 12 microarchitectural configurations. Our results show that \emph{microarchitectural variations significantly influence leakage behavior}. These findings highlight the importance of microarchitecture-aware analysis for real-world software security.

Beyond cache side channels, \sys provides a general framework for studying a wide range of side-channel behaviors under detailed hardware models. It enables (i) verification of software security for specific hardware targets, (ii) cross-platform leakage analysis, (iii) evaluation of emerging microarchitectural designs, and (iv) assessment of hardware and software countermeasures.

\noindent\textbf{Contributions.} The main contributions of this paper are:
\begin{itemize}[leftmargin=12pt]
    \item We propose \sys, a microarchitecture-aware framework for binary-level side-channel analysis that bridges the gap between abstract and hardware-driven approaches.
    \item We design and implement an open-source system integrating binary analysis with the gem5 simulator.
    \item We evaluate \sys on OpenSSL across 12 configurations, demonstrating improved leakage detection and uncovering new vulnerabilities.
    \item We provide an in-depth analysis of how microarchitectural features impact cache side-channel leakage.
\end{itemize}

\section{Background}\label{sec:back}
\subsection{Cache Side-Channel Leakage} 
Caches are fundamental to modern processors, reducing memory access latency by exploiting data locality. However, shared cache hierarchies across cores and processes introduce a critical vulnerability: \emph{cache side-channels}. In such attacks, an adversary infers sensitive information by observing cache access patterns induced by victim execution~\cite{gruss2015cache}.

Prior work has demonstrated several attack primitives, including Flush+Reload~\cite{yarom2014flush+} and Prime+Probe~\cite{liu2015last}. These attacks exploit the fact that secret-dependent computation can modulate cache states, enabling attackers to distinguish execution traces based on timing or contention. Furthermore, Power and EM side channels have demonstrated the capability in observing cache behavior such as hits and misses \cite{sehatbakhsh2020emsim}.

At the software level, cache leakage typically arises from two sources: \textit{secret-dependent control flow} and \textit{secret-dependent memory accesses (data-flow)}~\cite{coppens2009practical}. Control-flow leakage occurs when branching decisions depend on secret values, leading to divergent cache footprints. Access-pattern leakage arises when memory indices are directly influenced by secrets, exposing information through cache line accesses. Listing~\ref{code:exp} illustrates both cases.

Mitigation strategies span both hardware and software. Hardware techniques aim to eliminate timing channels via cache randomization, partitioning, flushing, or access control~\cite{godfrey2014preventing,varadarajan2014scheduler}. Software approaches include constant-time programming and automated analysis with patching~\cite{rane2015raccoon,liu2015ghostrider,wu2018eliminating,borrello2021constantine}. While constant-time design provides strong guarantees, it often incurs significant performance overhead and scalability challenges.

\begin{lstlisting}[frame=tb,float=t, language = C++, escapechar = !, mathescape=true, caption=A simple example to show the potential side-channel leakage scenarios for a program using a cache.,
    basicstyle = \ttfamily\bfseries\scriptsize, linewidth = 1\linewidth, label=code:exp] 
 s = &secret; // Sensitive value(s)
 m [size]; // A message with ``size'' characters
 *map; // A public array
 /* Control-flow side-channel */  
 if (s[0] == 0)
    x = m[0];
 else
    x = m[1];
 /* Access pattern side-channel */
 for (j=0; j<5; j++)
    tmp = encrypt (m[j], map[s[j]], &tmp);
 ct = tmp ^ map[s[0]];
 return ct; 
\end{lstlisting}

Consequently, recent work has focused on automated leakage detection using program and binary analysis techniques such as symbolic execution and fuzzing~\cite{doychev2015cacheaudit,wang2017cached,brotzman2019casym,guo2020exposing,jiang2022cache,oleksenko2020specfuzz,daniel2021hunting}. These approaches aim to identify vulnerable execution patterns and guide mitigation, but their effectiveness critically depends on how hardware behavior is modeled.

\subsection{Architecture vs. Microarchitecture Leakage}

A central challenge in cache side-channel analysis lies in accurately modeling hardware behavior. Existing approaches typically combine an analysis engine with a \emph{leakage model}, which is either: (i) an abstract model of the cache and processor, or (ii) a hardware-in-the-loop setup using real systems and binary instrumentation. As explained earlier, the model creates a flexibility-accuracy tradeoff. 

% Abstract models offer scalability and flexibility, enabling exploration of multiple configurations. However, they often miss subtle microarchitectural effects, such as replacement policies, associativity, and contention, that significantly influence cache behavior. As a result, they can produce inaccurate or incomplete leakage assessments.

\begin{table}[]
\centering
 \caption{Various likely outcomes for the cache access in line 14 of Listing~\ref{code:exp} based on different cache configurations.}
 \footnotesize
\begin{tabular}{|c||c|c|c|} \hline 

\multirow{2}{*}{Replacement Policy}   & \multicolumn{3}{|c|}{Associativity}\\
\cline{2-4}

  & 2 & 4 & 8 \\ \hline   \hline
\rowcolor[HTML]{D3D3D3} LRU  & M     & M     & H     \\ \hline
MRU  & H     & H     & H     \\ \hline
\rowcolor[HTML]{D3D3D3} Random & M     & H     & H     \\ \hline
FIFO  & M     & M     & H     \\ \hline
\multicolumn{4}{l}{\footnotesize H: Cache Hit, M: Cache Miss}
 \\ \end{tabular}

\label{tab:policy}
\end{table}

% In contrast, hardware-in-the-loop approaches capture real execution behavior with high fidelity, but are inherently limited to a fixed hardware configuration. This restricts their ability to analyze how changes in microarchitectural parameters impact leakage, or to generalize across platforms.

To illustrate this tradeoff, consider the access pattern in Listing~\ref{code:exp}. Even when high-level behavior is fixed, the resulting cache state can vary significantly depending on microarchitectural details. For example, whether a given access results in a hit or miss depends on cache associativity and replacement policy, as summarized in Table~\ref{tab:policy}. Such variations can directly affect the observability and exploitability of side channels.

This example highlights a key insight: \emph{cache leakage is inherently microarchitecture-dependent}, and accurate analysis requires modeling these effects systematically. In Section~\ref{sec:eval}, we show that such behaviors are prevalent in real-world software (e.g., OpenSSL). To address this gap, we introduce \sys, a framework that integrates detailed, parameterizable microarchitectural modeling into binary analysis, enabling both accuracy and configurability.

\subsection{Threat Model and Assumptions}\label{subc:threat}

We adopt a standard cache side-channel threat model consistent with prior work~\cite{brotzman2019casym,yuan2023cacheql,ma2023quantifying,nilizadeh2019diffuzz,jiang2022cache}. We assume an attacker that could snoop on the cache (as-per physical side channel techniques) or one that co-resides on the same hardware platform as the victim,  capable of observing cache activity through established side-channel techniques (e.g., Prime+Probe~\cite{liu2015last}). In particular, the attacker can infer which cache sets or lines, are accessed during program execution.

\sys is not designed to construct new attacks or enforce mitigations. Instead, its goal is to \emph{systematically identify potential leakage scenarios at the software level}. The insights produced by \sys can inform both software hardening and hardware design, and  can identify the precise instructions responsible for leakage. 

We consider two classes of leakage: \textit{secret-dependent control flow} (which we call path leakage) and \textit{secret-dependent memory accesses} (which we call data leakage).
We formalize key concepts below:

\begin{enumerate}[leftmargin=15pt]
    \setlength\itemsep{3pt}
    \item \textbf{\textit{Basic Block:}} A sequence of contiguous instructions with a single entry and exit point, i.e., no internal control-flow transfers (branches or jumps).
    
    \item \textbf{\textit{Path:}} An ordered sequence of executed basic blocks for a given input. \emph{Path divergence} occurs when different inputs lead to different execution traces (i.e., different block sequences or orderings).
    
    \item \textbf{\textit{Spatial and Temporal Indices:}} 
    The \emph{spatial index} refers to the memory location of a basic block, while the \emph{temporal index} captures its execution order. Since basic blocks may execute multiple times, leakage can arise from differences in either spatial layout or temporal ordering.
\end{enumerate}

\noindent\textbf{Cache State as Leakage Metric.}
Rather than relying on timing variability, we adopt a stronger abstraction: we assume the attacker can observe \emph{cache state changes} (e.g., hits/misses or accessed lines). This worst-case assumption makes our analysis independent of specific attack techniques and isolates the role of microarchitecture. It enables us to study leakage purely as a function of how program execution induces cache state transitions.

\noindent\textbf{Observation Points.}
Cache state changes are triggered by memory requests. Therefore, observing memory accesses (address + hit/miss outcome) is sufficient to reconstruct leakage-relevant behavior. Importantly, observation points depend on the level of the memory hierarchy: CPU-to-L1 interactions reflect program behavior, while L1-to-L2 interactions additionally capture microarchitectural effects (e.g., replacement policy, associativity).

\vspace{3pt}
\noindent\textbf{Vulnerability Definition.}
We define a vulnerability as the existence of two inputs that induce \emph{distinguishable cache states} at any point during execution. Such divergence may arise from (i) different execution paths (path leakage) or (ii) identical paths with different access patterns (data leakage).

\section{Designing \sys}\label{sec:cmac}
\begin{figure}
	\centering
	\includegraphics[width=.95\columnwidth]{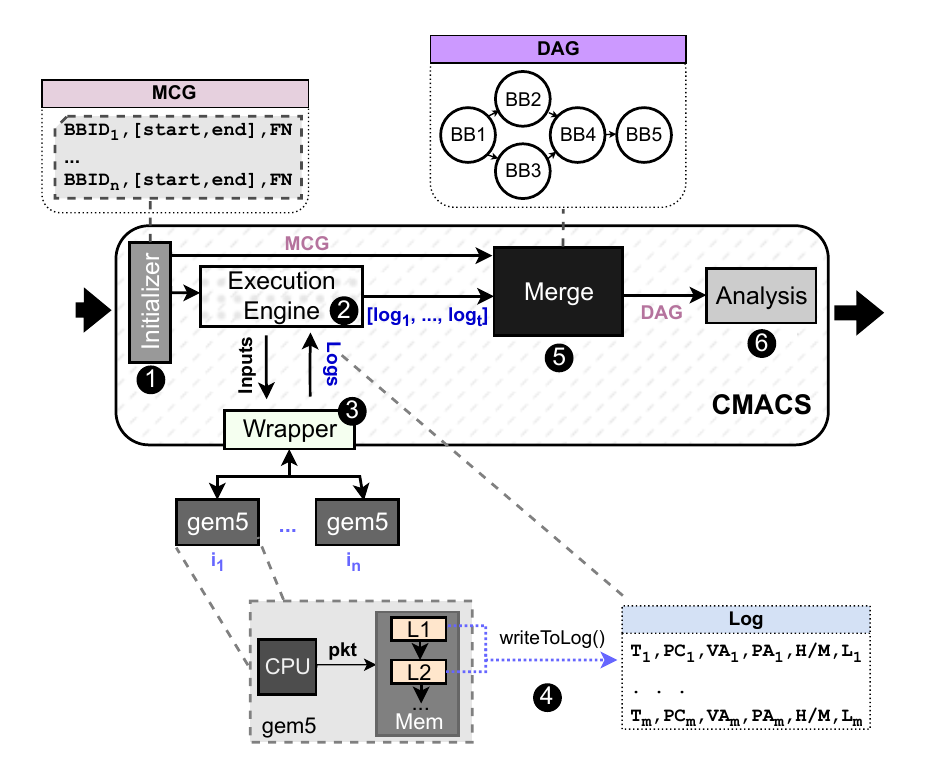}
	%\vspace{-3pt}
	\caption{\sys operates in six stages. During execution, it generates inputs and launches multiple \emph{parallel} threads, each running an independent instance of \textit{gem5}. The resulting traces are merged into a shared data structure by the main thread. This process continues until all inputs are processed, after which the aggregated data is analyzed to identify cache side-channel vulnerabilities.}
    \label{fig:runtime}
	%\vspace{-6pt}
\end{figure}

\subsection{Design Overview}\label{subc:overview}
 The overall design of \sys is illustrated in Figure~\ref{fig:runtime}. 

Our Python-based framework operates as follows. Given a program binary, \sys first extracts basic blocks (\circled{1}) and constructs a metadata control-flow graph (MCG). It then generates concrete inputs and launches multiple parallel instances ($i_1$--$i_n$) of a modified \textit{gem5} simulator to execute the program under different inputs (\circled{2}--\circled{3}). During execution, \textit{gem5} produces fine-grained microarchitectural logs (\circled{4}), as well as the execution flow.

\sys analyzes the logs and performs a merging, forming a Directed Acyclic Graph (DAG) representing both the execution path and the cache access pattern (\circled{5}). With this graph, \sys can detect vulnerabilities (\circled{6}). The final output is a vulnerability report summarizing both control-flow and data-dependent leakage, along with the precise attribution of each vulnerability to the corresponding assembly instruction(s).

To address the runtime challenges of integrating detailed microarchitectural simulation, we introduce several key optimizations. \textbf{(a)} We extend \textit{gem5} to support lightweight, per-transaction logging of custom cache statistics. \textbf{(b)} We encapsulate each simulation and analysis instance into independent processes, enabling scalable parallel execution. \textbf{(c)} To mitigate path explosion, we leverage operation execution integrity (OEI)~\cite{sun2020oat} to restrict analysis to regions of interest and extend \textit{gem5} logging to support this selective instrumentation.

\subsection{Initializer}\label{subc:init}

In the first stage, \sys initializes its internal state and analyzes the input binary to construct an \textsf{MCG}. The binary is first disassembled, and basic blocks are extracted by identifying control-flow instructions (e.g., branches and jumps in x86). Each basic block is assigned a unique identifier (\textsf{BBID}), and a mapping from instruction addresses to \textsf{BBID}s is created.

Additionally, \sys builds a mapping between function names (\textsf{FN}) and their corresponding address ranges. This information is later used to identify and restrict analysis to user-defined critical regions.
\sys also processes user-defined parameters at this stage, including the number of threads, target functions, and the number and size of inputs. These parameters guide execution and enable flexible deployment across different analysis scenarios.

\subsection{Execution Engine and \textit{gem5} Logging}

To capture microarchitecture-aware behavior, \sys integrates with a modified \textit{gem5} simulator through a lightweight wrapper that manages input generation, execution, and log collection.

We considered two approaches for capturing cache behavior: (i) in-simulation inspection via the \textit{gem5} debugger and (ii) post-execution logging. While the former enables fine-grained introspection, it incurs significant overhead and complicates cross-input comparison. Instead, we adopt a logging-based design, leveraging the observation that for deterministic workloads (e.g., cryptographic code), cache behavior is reproducible given a fixed initial state.

We extend \textit{gem5} to log cache access events at each level of the memory hierarchy. Since communication in \textit{gem5} is packet-based, we instrument cache components to record relevant statistics for each access. This enables independent logging across cache levels while remaining agnostic to CPU and memory implementations.

Concretely, we modify the \texttt{BaseCache} module to support logging and introduce a \texttt{writeToLog()} function that extracts key fields from each packet (\textsf{pkt}). For every cache access, we record the \emph{tick}, \emph{program counter (PC)}, \emph{virtual and physical addresses}, and \emph{hit/miss outcome}. The \emph{tick} captures temporal ordering, while the remaining fields characterize the cache state at that point in execution. These logs provide a fine-grained, time-resolved view of cache behavior (Figure~\ref{fig:runtime}, Step~\circled{4}). At the end, three main file types are generated: (i) \textit{Program Path}, (ii) \textit{CPU-L1 Requests}, (iii) \textit{L1-L2 Requests}.

\sys further exploits parallelism by executing multiple \textit{gem5} instances concurrently. Each input is processed independently in a separate worker process, while a central coordinator manages input generation and incrementally merges results. This design enables scalable exploration of execution paths under diverse inputs. 

\begin{figure}[t]
	\centering
	\includegraphics[width=\columnwidth]{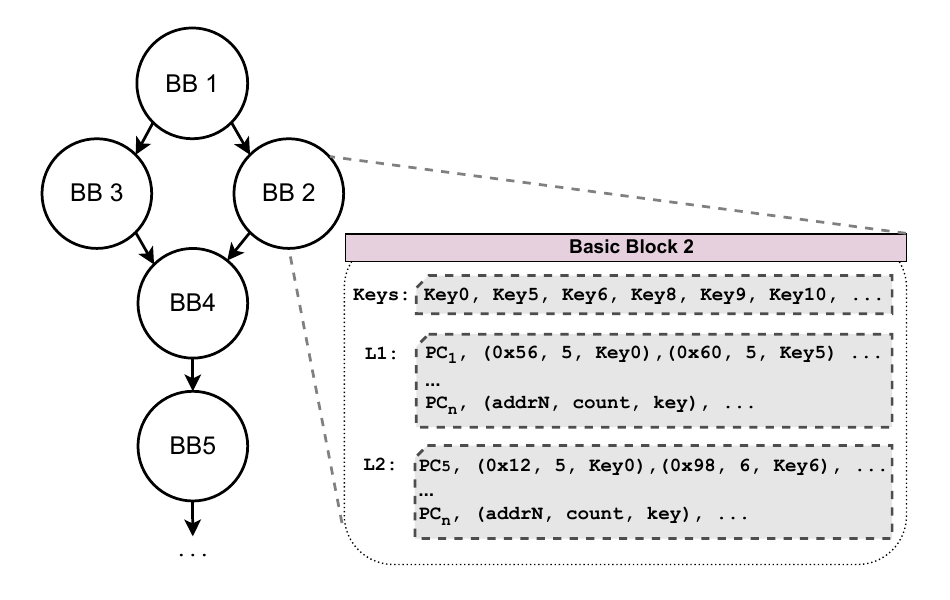}
	%\vspace{-3pt}
	\caption{Merged Directed Acyclic Graph.}
    \label{fig:cmacs_graph}
	%\vspace{-6pt}
\end{figure}

\subsection{Merging and Analyzing}
To simplify and streamline analysis in later stages, we merge the results from all keys into a single file. We consider two types of merging: (i) path divergence merge and (ii) data divergence merge. These divergences are not orthogonal, so we address them in a unified manner.

\begin{figure}
	\centering
	\includegraphics[width=\columnwidth]{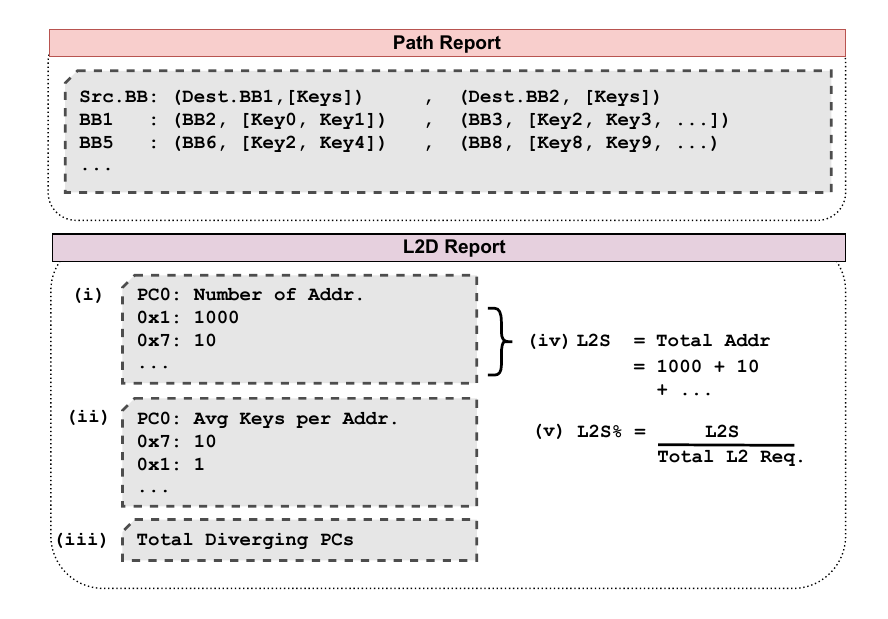}
	%\vspace{-3pt}
	\caption{Example reports produced by \sys.}
    \label{fig:cmacs_graph}
	%\vspace{-6pt}
\end{figure}

We begin by parsing the \textit{Program Path} file for all traces and merging each trace’s program path into a merged directed acyclic graph (DAG) (Figure~\ref{fig:cmacs_graph}), where each node represents a basic block. This merges all path divergences. Then, for each key, we process its \textit{CPU–L1 Requests} and \textit{L1–L2 Requests} files by iterating through their entries. Note that each line in these files contains the program counter (PC) where the memory request is made; thus, we can match this to each basic block (node) within the graph. When a match is found, the corresponding node stores this request information. If no match is found at a given node, traversal continues along the directed edges to subsequent nodes until the appropriate match is identified. We repeat this for subsequent keys, and when a request from the same PC with a different address is encountered (data divergence), the node aggregates these addresses under the same PC entry, merging the data divergence. 

With this representation, divergence identification becomes trivial. Path divergence at the program level is represented as branching in the DAG (i.e., multiple outgoing edges from a node), while data divergence at the L1 and L2 caches, as well as path divergence at the L2 cache, is captured within each node’s PC entry through the presence of multiple associated addresses. Furthermore, this data structure enables efficient and scalable divergence analysis, as each node can be analyzed independently and thus, in parallel. The merge and analysis are performed on-the-fly, allowing the process to operate in parallel with the gem5 logging process.

\subsection{Vulnerability Reporting}
\sys generates several reports and metrics using the DAG:

\begin{enumerate}[leftmargin=15pt]
    \setlength\itemsep{3pt}

    \item \textbf{\textit{Path Leakage Report:}} This report summarizes any control-flow path leakage exhibited by the program. For each branching basic block, it reports the number of keys for each destination basic block.

    \item \textbf{\textit{L1 Data Divergence Report:}} This report summarizes the PCs that exhibit data divergence. Specifically, it includes: (i) PCs ranked by the number of distinct addresses observed, (ii) PCs ranked by the average number of keys associated with each observed address, and (iii) the total number of PCs, counting occurrences at different temporal indices separately. The first two metrics help developers effectively identify and prioritize potential issues, while the third reflects the number of potential observation points available to an adversary monitoring activity at the CPU–L1 level.
    
    \item \textbf{\textit{L2 Data Divergence Report:}} This report is analogous to the L1D report, but computed at the L2 cache level. It reflects the information available to an adversary observing activity at the L1–L2 interface.
    
    \item \textbf{\textit{L2 Divergence Sum Metric (L2S):}} Computing the total number of diverging PCs captures only the number of divergence points, but not how many keys diverge at each point. To address this, L2S is computed as the total number of diverging addresses across all PCs exhibiting Data Divergence at the L1-L2 Level. We also define L2S\%, obtained by normalizing L2S by the total number of L2 requests. L2S provides insight into the variability of trace leakage across keys, while L2S\% reflects the relative noisiness of observing this variability.

\end{enumerate}

It is worth emphasizing that, although our current setup only includes two cache levels, \sys can be extended to arbitrary cache hierarchies, since both the logging and analysis components are designed to be extensible.

\section{Implementation, Setup, and Methodology}\label{sec:setup}
%\subsection{Methodology and Research Questions}

We evaluate \sys using the following research questions:

\vspace{2pt}
\noindent \textbf{RQ1:} Can \sys uncover vulnerabilities, and what are their root causes?

\vspace{2pt}
\ignore{
\noindent \textbf{RQ2:} \st{Which microarchitectural features contribute most to data-dependent leakage, and how do they affect control-flow leakage?} \textcolor{red}{What systematic trends exist across microarchitectural features with respect to increasing or decreasing leakage?}
}
\noindent \textbf{RQ2:} Which microarchitectural features contribute most to leakage?

\vspace{2pt}
\noindent \textbf{RQ3:} How do application behaviors vary across microarchitectural configurations, and why?

\vspace{2pt}
We next describe our implementation and experimental setup.

\subsection{Implementation}
\begin{table}[t]
  \centering
  \caption{Configurations of L1d used in this paper for \textit{gem5}, with Config0 being the baseline. For all configurations, we used an 8-way 2MB L2d. (WBu: write buffers, WB: write-back clean lines).}
  \resizebox{\columnwidth}{!}{
  \begin{NiceTabular}{|>{\columncolor{gray!20}}c||*{5}{>{\columncolor{white}}c|}}
    \hline
    \textbf{Config} & \textbf{L1d Size} & \textbf{Assoc.} & \textbf{Replace.} & \textbf{WBu} & \textbf{WB} \\
    \hline
    \hline
    0   & 64 kB  & 2  & LRU     & 8  & Y  \\
    \hline
    1   & 32 kB  & 2  & LRU     & 8  & Y  \\
    \hline
    2   & 128 kB & 2  & LRU     & 8  & Y  \\
    \hline
    3   & 64 kB  & 1  & LRU     & 8  & Y  \\
    \hline
    4   & 64 kB  & 4  & LRU     & 8  & Y  \\
    \hline
    5   & 64 kB  & 8  & LRU     & 8  & Y  \\
    \hline
    6   & 32 kB  & 8  & LRU     & 8  & Y  \\
    \hline
    7   & 64 kB  & 2  & FIFO    & 8  & Y  \\
    \hline
    8   & 64 kB  & 2  & PLRU    & 8  & Y  \\
    \hline
    9   & 64 kB  & 2  & RRIP    & 8  & Y  \\
    \hline
    10  & 64 kB  & 2  & Random  & 8  & Y  \\
    \hline
    11  & 64 kB & 2  & LRU     & 4  & Y  \\
    \hline
    12  & 64 kB  & 2  & LRU    & 8  & N  \\
    \hline
  \end{NiceTabular}
  }
\label{tab:config}
\end{table}
\sys is implemented in Python (\(\sim\)2.9K LOC) and integrates with a modified \textit{gem5} simulator, where we introduce lightweight logging support (20 LOC). The full system will be \textbf{open-source}.

Our experiments generate approximately 80\,GB of raw logs, which are compressed to 14\,GB using standard techniques.

\vspace{3pt}
\noindent \textbf{Runtime.}
Experiments are conducted on a 10-core Intel 11th-generation CPU with 256\,GB RAM (no GPU acceleration). Each configuration--application pair requires approximately 1.5 hours. Our optimizations reduce runtime by over an order of magnitude compared to a naive implementation.

\sys is primarily CPU-bound; increasing parallelism improves throughput but also increases memory usage, which we cap at 40\,GB. While our current implementation is in Python, migrating analysis components to a compiled language could further improve performance.

\subsection{Experimental Setup}

\noindent \textbf{Microarchitecture Configuration.}
We use \textit{gem5}~\cite{binkert2011gem5} with the in-order \texttt{X86TimingSimpleCPU} model and a two-level cache hierarchy. Default parameters from \texttt{se.py} are used as a baseline.

We evaluate 12 configurations (Table~\ref{tab:config}), varying one parameter at a time to isolate its effect on leakage. Specifically, we explore variations in L1D cache size, associativity, and replacement policy, while keeping other parameters fixed.

\vspace{3pt}
\noindent \textbf{Benchmarks.}
We evaluate \sys on seven cryptographic algorithms from OpenSSL (v3.0.9), compiled statically using GCC 9.4.0 to minimize runtime variability. Each experiment uses 1000 inputs, while the plaintext and IV are fixed. This ensures that any variation in cache behavior is solely due to secret-dependent execution. We verify simulation determinism by re-running identical inputs and observing consistent cache traces across executions. %\textcolor{red}{Comment: we don't need to mention determinism, if anything determinism is bad. Why is it bad???}

\begin{table*}[t]
    \centering
     \caption{Leakage results for different applications and configurations (see Table~\ref{tab:config}). Results are reported for \textit{fixed} inputs. `P' is \textit{path-dependent} (i.e., sensitive control-flow) leakages while `D' shows \textit{data-dependent} vulnerabilities.}
    \resizebox{\textwidth}{!}{
        % \begin{NiceTabular}{|>{\columncolor{yellow!20}}c|| *{16}{>{\columncolor{gray!25}}c|>{\columncolor{gray!10}}c|>{\columncolor{white}}c|>{\columncolor{white}}c|}}
        \begin{NiceTabular}{|c||*{7}{c|c|c|c|}}
        \CodeBefore
    \columncolor{yellow!20}{1}
    \columncolor{gray!25}{2,6,10,14,18,22,26}
    \columncolor{gray!10}{3,7,11,15,19,23,27}
\Body
            \hline
             {\rowcolor{blue!20}} & \multicolumn{4}{c}{\textbf{des-cbc}} & \multicolumn{4}{c}{\textbf{des-ecb}} & \multicolumn{4}{c}{\textbf{aes-ecb}} & \multicolumn{4}{c}{\textbf{cast5-cbc}} & \multicolumn{4}{c}{\textbf{cast5-ecb}} & \multicolumn{4}{c}{\textbf{aria-256-cfb8}} & \multicolumn{4}{c}{\textbf{seed-cbc}} \\
            \hline
             & \textbf{P}  & \textbf{L1D}  & \textbf{L2D} & \textbf{L2S(\%)}  & \textbf{P}  & \textbf{L1D}  & \textbf{L2D} & \textbf{L2S(\%)}  & \textbf{P}  & \textbf{L1D}  & \textbf{L2D} & \textbf{L2S(\%)}  & \textbf{P}  & \textbf{L1D}  & \textbf{L2D} & \textbf{L2S(\%)}  & \textbf{P}  & \textbf{L1D}  & \textbf{L2D} &\textbf{ L2S(\%)}  & \textbf{P}  & \textbf{L1D}  & \textbf{L2D} & \textbf{L2S(\%)}  & \textbf{P}  & \textbf{L1D}  & \textbf{L2D} & \textbf{L2S(\%)} \\
            \hline
            \hline
           % \rowcolor{yellow!50}
            0 & 19 & 414 & 287 & 10k (61.8) 
              & 16 & 416 & 316 & 10k (62.2) 
              & 17 & 64 & 4 & 0 (0) 
              & 19 & 421 & 389 & 46k (87.8) 
              & 16 & 421 & 400 & 46k (87.8) 
              & 9 & 2k & 349 & 21k (56.2)
              & 19 & 352 & 315 & 26k (80.3) \\
            \hline\hline
            1 & 0 & 0 & 0 & 0 (-22) 
              & 0 & 0 & 0 & 0 (-21.2)
              & 0 & 0 & 0 & 0 (0)
              & 0 & 0 & 0 & 0 (-13.0)
              & 0 & 0 & 0 & 0 (-13.0)
              & 0 & 0 & 0 & 0 (-26.0) 
              & 0 & 0 & 0 & 0 (-17.6) \\
            \hline
            2 & 0 & 0 & 0 & 0 (11.2) 
              & 0 & 0 & 0 & 0 (11.5) 
              & 0 & 0 & 0 & 0 (15.5)
              & 0 & 0 & 0 & 0 (4.57)
              & 0 & 0 & 0 & 0 (4.57)
              & 0 & 0 & -4 & -423 (15.4) 
              & 0 & 0 & 0 & 0 (6.7) \\
            \hline
            3 & 0 & 0 & 8 & 160 (-12)  
              & 0 & 0 & 8 & 160 (-12)  
              & 0 & 0 & 0 & 0 (0)
              & 0 & 0 & 0 & 1148 (-6)
              & 0 & 0 & 0 & 1009 (-6)
              & 0 & 0 & 0 & -139 (14.4) 
              & 0 & 0 & 3 & 1317 (-8) \\
            \hline
            4 & 0 & 0 & 0 & 0 (3.4)  
              & 0 & 0 & 0 & 0 (3.4)  
              & 0 & 0 & 0 & 0 (0)
              & 0 & 0 & 0 & 0 (1.5)
              & 0 & 0 & 0 & 0 (1.5)
              & 0 & 0 & 0 & 0 (5.2)
              & 0 & 0 & 0 & 0 (2.3) \\
            \hline
            5 & 0 & 0 & 0 & 0 (4.77) 
              & 0 & 0 & 0 & 0 (4.77) 
              & 0 & 0 & 0 & 0 (0)
              & 0 & 0 & 0 & 0 (2.1)
              & 0 & 0 & 0 & 0 (2.1)
              & 0 & 0 & 0 & 0 (8.0)
              & 0 & 0 & 0 & 0 (3.2) \\
            \hline
            6 & 0 & 0 & 0 & 0 (-24)  
              & 0 & 0 & 0 & 0 (-24) 
              & 0 & 0 & 0 & 0 (0)
              & 0 & 0 & 0 & 0 (-14.8)
              & 0 & 0 & 0 & 0 (-14.7)
              & 0 & 0 & -4 & -423 (-30) 
              & 0 & 0 & 0 & 0 (-19.7) \\
            \hline
            7 & 0 & 0 & 0 & 0 (-2.5) 
              & 0 & 0 & 0 & 0 (-2.5) 
              & 0 & 0 & 0 & 0 (0)
              & 0 & 0 & 0 & 0 (-1.2)
              & 0 & 0 & 0 & 0 (-1.2)
              & 0 & 0 & 0 & 0 (-2.4)
              & 0 & 0 & 0 & 0 (-1.7) \\
            \hline
            8 & 0 & 0 & 0 & 0 (0) 
              & 0 & 0 & 0 & 0 (0) 
              & 0 & 0 & 0 & 0 (0)
              & 0 & 0 & 0 & 0 (0)
              & 0 & 0 & 0 & 0 (0)
              & 0 & 0 & 0 & 0 (0)
              & 0 & 0 & 0 & 0 (0) \\
            \hline
            9 & 0 & 0 & 0 & 0 (-1.09) 
              & 0 & 0 & 0 & 0 (-1.11) 
              & 0 & 0 & 0 & 0 (0)
              & 0 & 0 & 0 & 0 (-0.5)
              & 0 & 0 & 0 & 0 (-0.5)
              & 0 & 0 & 0 & 0 (0.1)  
              & 0 & 0 & 0 & 0 (-0.7) \\
            \hline
            10 & 0 & 0 & 5 & 120 (-8) 
               & 0 & 0 & 23 & 373 (-7)  
               & 0 & 0 & 0 & 0 (0)
               & 0 & 0 & 0 & 492 (-4)
               & 0 & 0 & 0 & 290 (-4)
               & 0 & 0 & 30 & 404 (-3.7) 
               & 0 & 0 & 2 & 421 (-5)\\
            \hline
            11 & 0 & 0 & 0 & 0 (0) 
               & 0 & 0 & 0 & 0 (0) 
               & 0 & 0 & 0 & 0 (0)
               & 0 & 0 & 0 & 0 (0)
               & 0 & 0 & 0 & 0 (0)
               & 0 & 0 & 0 & 0 (0) 
               & 0 & 0 & 0 & 0 (0) \\
            \hline
            12 & 0 & 0 & 0 & 0 (0) 
               & 0 & 0 & 0 & 0 (0) 
               & 0 & 0 & 0 & 0 (0)
               & 0 & 0 & 0 & 0 (0)
               & 0 & 0 & 0 & 0 (0)
               & 0 & 0 & 0 & 0 (0) 
               & 0 & 0 & 0 & 0 (0) \\
            \hline
        \end{NiceTabular}
    }
    \label{tab:my_label}
\end{table*}

We focus on the \texttt{enc\_main()} function as the region of interest, which serves as the entry point for encryption routines. While \sys supports full-program analysis, this restriction balances coverage and runtime.

Inputs are generated as random ASCII keys. We consider both \textit{fixed} and \textit{random} input modes; however, we report results for the fixed mode to ensure comparability across configurations.

Finally, while we use OpenSSL as a representative workload, \sys is general and can be applied to arbitrary binaries and cache configurations. Importantly, our selected benchmarks are \emph{not} intended to be constant-time and are intentionally chosen to expose realistic leakage behavior, allowing us to highlight \sys effectiveness in detecting subtle and diverse side-channel vulnerabilities.

\section{Evaluation}\label{sec:eval}

Results are summarized in Table~\ref{tab:my_label}. We report the following summarized statistics as previously defined: \textbf{(i)} Total Path Divergences (P); \textbf{(ii)} Total Data Diverging PCs at CPU-L1 (L1D); \textbf{(iii)} Total Data Diverging PCs at L1-L2 (L1D); \textbf{(iv)} The L2 Divergence Sum (L2S); and \textbf{(v)} Divergence Percentage (L2S\%) defined as L2S divided by the total number of L2 requests. For the baseline configuration, we report absolute values, while for subsequent configurations, we report \textit{differences} relative to the baseline.

It is important to note that we report the summarized metrics, which are aggregated across multiple keys, and that for any given key, its access pattern may differ across configurations. Thus, even if different configurations yield the same L2D and L2S values, this does not imply that the L2 access patterns for a given key are identical. Instead, these aggregated metrics provide statistical insight into how cache configurations influence results relative to the baseline.

To better understand these results, we divide our analysis into three parts: (i) path-dependent divergences, (ii) data-dependent divergences, and (iii) the impact of cache configuration.

% \begin{lstlisting}[frame=tb,float=t, language = C++, caption=Final buffer flush introduces path divergence across all applications.,
%     basicstyle = \ttfamily\bfseries\scriptsize, linewidth = 1\linewidth, label=code:path-dependent-write]
% case BIO_CTRL_FLUSH:
% /* do a final write */
%  again:
%     while (ctx->buf_len != ctx->buf_off) {
%         pend = ctx->buf_len - ctx->buf_off;
%         i = enc_write(b, NULL, 0);
%         ....
%     }
%     ..
%     ret = EVP_CipherFinal_ex(..);
% \end{lstlisting}

\vspace{3pt}
\noindent\textbf{Path-Dependent Divergences.}
We observe a consistent pattern of path divergence across all evaluated ciphers. Upon investigation, we trace this divergence to OpenSSL’s \texttt{enc\_write} function, which invokes standard I/O routines such as \texttt{fwrite}.

\begin{lstlisting}[frame=tb,float=t, language = C++, caption=Branching behavior inside I/O routines causing path divergence.,
    basicstyle = \ttfamily\bfseries\scriptsize, linewidth = 1\linewidth, label=code:path-dependent-io]
00000000007b15d0 <_IO_new_file_overflow>:
    ...
    7b1633: movzbl %bl,%eax 
    ...
    7b163a: retq   
    ...
    7b16de: callq  7b0b40 <_IO_new_do_write> 
\end{lstlisting}

The root cause of this divergence can be attributed to the implementation of \texttt{fwrite} invoked when writing the ciphertext into a file. When compiled on an Ubuntu 20.04.6 LTS (Linux kernel 6.8.0-106-generic, glibc 2.31) container, \texttt{fwrite} allocates internal buffers to temporarily store data before writing it to a file. In this particular setup, \texttt{fwrite} flushes its buffer whenever certain conditions occur. One such condition is when the `\textbackslash n' character is encountered, and another is when the buffer is full. A snippet of this branching behavior can be seen in the \texttt{\_IO\_new\_file\_overflow} subroutine, as shown in Listing~\ref{code:path-dependent-io}. Note that this is not the only subroutine. Interestingly, this behavior is not present in another setup: Ubuntu 22.04.5 LTS (Linux kernel 6.8.0-106-generic, glibc 2.35).

% Although this vulnerability may not be directly exploitable, it demonstrates \sys's ability to capture library-level effects beyond those arising solely from OpenSSL.
Although this vulnerability may not be directly exploitable in isolation, it reveals an important class of leakage that arises from interactions with underlying libraries. This highlights \sys's ability to uncover non-obvious, cross-layer effects that extend beyond application-level logic and are often missed by prior analysis tools.

\vspace{3pt}
\noindent\textbf{Data Leakage due to compiler transformation and third-party libraries.} The first discovered data divergence is at the start of the encryption (for all applications) function, where the \texttt{set\_hex} function is called (shown in Listing~\ref{code:ossl-set-hex}). Its purpose is to convert character data types to integers for processing, while \texttt{set\_hex} is a wrapper around it for error checking. Interestingly, these functions create cache divergences.

\begin{lstlisting}[frame=tb,float=t, language = C++, caption=The code snippet for OPENSSL set\_hex() function that causes a data-dependent leakage across all applications.,
    basicstyle = \ttfamily\bfseries\scriptsize, linewidth = 1\linewidth, label=code:ossl-set-hex]
static int set_hex(const char *in, unsigned char *out, 
                   int size)
{
    int i, n;
    unsigned char j;
    ...
    for (i = 0; i < n; i++){
        j = (unsigned char)*in++;
        /* isxdigit is a C-Library function call */
        if (!isxdigit(j)) {
            ....
            return 0;
        }
        ...
    }
    ...
}
\end{lstlisting}

Specifically, within \texttt{set\_hex}, the \texttt{isxdigit} function (provided by the C standard library) is called to check whether the inputs are hexadecimal digits. However, under the hood, it creates a call to a lookup table: \texttt{<\_\_ctype\_b\_loc>} (shown in Listing~\ref{code:set-hex-asm}), where different inputs result in different table addresses, thus creating data-dependent divergences. 
\begin{lstlisting}[frame=tb,float=t, language = customasm, caption=set\_hex() creates a call to a lookup table (\_\_ctype\_b\_loc) which generates a data-dependent access pattern. ,
    basicstyle = \ttfamily\bfseries\scriptsize, linewidth = 1\linewidth, label=code:set-hex-asm]
000000000041b9c0 <set_hex>:
  41b9c0: push  %r14
  ...
  41b9fe: callq 78e050 <__ctype_b_loc> 
  ...
  41ba30: callq 5b4820 <OPENSSL_hexchar2int>
  ...
00000000005b4820 <OPENSSL_hexchar2int>:
  ...
  5b4836: lea   0x2fa5a3(%rip),%rax   # <CSWTCH.28>
  ...
\end{lstlisting}

% Interestingly, these divergences leak into the L2 cache under ``ecb'' configuration, but not for ``cbc'' configurations. Notice in Listing~\ref{code:enc-set-hex} that the \texttt{set\_hex} function is called when checking if the salt/IV is a valid value (line 6), as well as checking if the key is valid (line 14). In ``cbc'', both \texttt{set\_hex} functions are executed as there is an IV, so once the first \texttt{set\_hex} is performed on the IV, the lookup tables are now preloaded into L1d, so when \texttt{set\_hex} is executed on the key there is a recorded divergence in L1d but not L2. However, because ``ecb'' does not use an IV as part of its cryptosystem, the first instance of \texttt{set\_hex} being performed is when checking the validity of the key. This lack of preloading results in a cache divergence being observed in the L2 cache.

% Overall, this explains why ``cbc'' configurations have lower L1 and L2 data-dependent leakage compared to ``ecb'' (e.g., see the number of L2 data divergences in DES and AES, ecb vs. cbc, in Table~\ref{tab:my_label}).

Interestingly, these divergences propagate differently across cache levels depending on the cipher mode. Specifically, we observe leakage in the L2 cache under \texttt{ecb} configurations, but not under \texttt{cbc}. As shown in Listing~\ref{code:enc-set-hex}, the \texttt{set\_hex} function is invoked both when validating the salt/IV (line 6) and when validating the key (line 14).

In \texttt{cbc} mode, both calls are executed since an IV is present. As a result, the first invocation of \texttt{set\_hex} (for the IV) effectively preloads the relevant lookup tables into the L1 data cache. Consequently, when \texttt{set\_hex} is later executed for the key, the induced divergence manifests primarily at the L1 level, with minimal or no observable effect at L2. In contrast, \texttt{ecb} mode does not use an IV; thus, the first invocation of \texttt{set\_hex} occurs during key validation. Because the lookup tables have not been preloaded into the cache hierarchy, this access results in observable divergence at the L2 level.

Overall, this behavior explains why \texttt{cbc} configurations exhibit lower L1 and L2 data-dependent leakage compared to \texttt{ecb} (e.g., see the L2 divergence counts for DES, AES, and CAST5e in Table~\ref{tab:my_label}). It highlights how subtle differences in execution order and cache warm-up effects can significantly influence leakage across the memory hierarchy.
\begin{lstlisting}[frame=tb,float=t, language = C++, caption=The difference between how set\_hex() function is preloaded in ``ecb'' vs. ``cbc'' causes more L2D cache leakage in the ``ecb'' configurations across multiple applications.,
    basicstyle = \ttfamily\bfseries\scriptsize, linewidth = 1\linewidth, label=code:enc-set-hex]
/* set_hex execution on salt is path dependent */
if (nosalt) {
    sptr = NULL;
} else {
    if (... && !set_hex(hsalt, salt, saltlen)) {
        ....
    }
}
    ...
if (hkey != NULL) {
    /* This set_hex hasn't been preloaded in ecb */
    if (!set_hex(.., key, ...))) {
        ...
    }
}
\end{lstlisting}

% It should be noted that these cache divergences are avoidable by explicitly specifying compiler flags; however, we note that specifying these flags resulted in other divergences. 

% This example demonstrates how \sys can detect overlooked vulnerabilities in code that seems secure in theory but may be compromised by unforeseen factors like third-party libraries, compiler transformations, and cache access patterns.

%TODO** :Fix this last sentence, the grammar is wrong.

\begin{lstlisting}[frame=tb,float=t, language = C++, escapechar = !, mathescape=true, caption=Code snippet for des-cbc. While the code does not have a timing channel it still has several secret-dependent access (lines 11-19).,
    basicstyle = \ttfamily\bfseries\scriptsize, linewidth = 1\linewidth, label=code:des-cbc] 
void DES_set_key_unchecked(const_DES_cblock *key, 
                        DES_key_schedule *schedule)
{
 in = &(*key)[0];
 c2l(in, c); 
 c2l(in, d); // c and d are secret-dependent.
 ...
 for (i = 0; i < ITERATIONS; i++) {
  ...
  s = des_skb[0][(c) & 0x3f] |
    des_skb[1][((c>>6L) & 0x03) | ((c >> 7L) & 0x3c)] |
    des_skb[2][((c>>13L) & 0x0f) | ((c>>14L) & 0x30)] |
    des_skb[3][((c>>20L) & 0x01) | ((c>>21L) & 0x06)] |
               ((c>>22L) & 0x38)];
  ...
 }
...
}
\end{lstlisting}

\begin{lstlisting}[frame=tb,float=t, language = C++, caption=The S-Box in AES does not use a static array-making it secure against side-channel attacks.,
    basicstyle = \ttfamily\bfseries\scriptsize, linewidth = 1\linewidth, label=code:aes-s-box]
static void SubWord (u32 *w)
{
  u32 x, y, a1, a2, a3, a4, a5, a6;
  x = *w;
  y = ((x & 0XFEFEFEFEu) >> 1)|((x & 0x01010101u) << 7);
  ...
  a1 = x;
  a1 ^= (x & 0xF0F0F0FOu) >> 4;
  a2 = ((x & 0xCCCCCCCCu) >> 2)|((x & 0x33333333u)<< 2);
  ...
}
\end{lstlisting}

\vspace{3pt}
\noindent\textbf{Data Leakage due to access to static arrays during encryption.}
During the cryptographic encryption process, we observe several data-dependent leakages, often due to accesses to static arrays. The \texttt{DES\_set\_key\_unchecked} function shown in Listing~\ref{code:des-cbc} is one such example. Notice that \texttt{des\_skb}, a static array, is accessed by using `c' or `d' within the index computation (lines 7-8), both of which are derived from the key. Therefore, the part of the array that is loaded into the cache is dependent on the key (lines 12-20), causing different addresses to be loaded for the same program counter (PC).

We note that this behavior is seen in nearly all of the ciphers. Furthermore, depending on the S-Box access pattern, different cache hit and miss patterns arise, creating a timing channel that is observable at the tick-level granularity. Interestingly, AES has the option not to use a static array approach when performing the S-Box accesses. Instead, as seen in Listing~\ref{code:aes-s-box}, the entire S-Box is operated on via arithmetic operations; thus, there is no data leakage as all operations are within the CPU.

\noindent\textbf{Impact of Cache Configuration on Vulnerabilities.}

\textbf{(1) Cache Size.} It generally does not affect the presence of root divergences (L2D) or the divergence sum (L2S). However, L2S\% does vary, with smaller cache sizes consistently resulting in lower L2S\%. This can be explained by the fact that smaller L1 caches generate more L2 requests. Consequently, from an attacker's perspective, a larger number of observed requests are unexploitable, while the number of exploitable requests remains unchanged, resulting in a noisier environment. Moreover, the extent to which L2S\% changes with cache size varies significantly across programs.

\textbf{(2) Associativity.}
Unlike cache size, associativity consistently affects the presence of root divergences (L2D), but its impact varies across programs. CAST5, for instance, shows no change in the number of root divergences across different associativity levels. For DES and SEED, an associativity of one results in increased leakage to L2, along with a higher divergence sum. This is expected, as the number of conflict misses increases with decreasing associativity. However, increasing associativity does not necessarily reduce divergences, as associativity levels from 2 to 8 perform similarly on all metrics. Interestingly, higher associativity combined with a smaller cache size does not produce any change in L2D for many ciphers, suggesting that leakage behavior does not necessarily correlate with the regular memory access behavior. Thus, these programs can exhibit better performance and reduced L2 requests while still statistically leaking more information.

\textbf{(3) Replacement policy.}
It has only a limited impact on leakage behavior, as demonstrated by the small change in L2S\%. The only policy with some variability is the random replacement. A likely explanation is that these ciphers exhibit sparse memory access patterns and reduce the influence of cache replacement decisions. 

\textbf{(4) Writeback effects.}
Although writebacks are typically not observable in standard side-channel models, analyzing them reveals additional microarchitectural sensitivities. We observe that identical memory accesses can lead to different eviction patterns depending on prior execution history, introducing new divergences. This effect is particularly pronounced in applications with sparse memory access patterns.

%A similar behavior is seen when S-box accesses are made for nearly all of the ciphers. Taking DES as an example, its S-Box is encoded as a static array, and sections of that array are loaded based on the value ``u'' (shown in Listing~\ref{code:des-s-box}) by the \texttt{D\_ENCRYPT} function. This, similarly, results in different addresses being loaded for the same instruction.  Furthermore, depending on the S-Box access pattern, different cache hit and miss patterns arise, creating a timing channel that is observable at the tick-level granularity.

%Similar to DES, CAST, ARIA, and SEED also have a static array S-box access. It is interesting to note that cast5-ecb and cbc are generally more susceptible to microarchitectural changes than other ciphers, and we believe that this is because cast5 exhibits more sparseness in its memory access over other ciphers.

% \hl{Some comments about how CAST, aria, and seed perform here. They seem to be similar to others, except cast5-ecb, so we can make a generic comment on similar behavior was observed in them and explain why cast5-ecb is different.}

% \medskip
% Overall, these results demonstrate that cache side-channel leakage arises from a complex interplay between software behavior, compiler transformations, and microarchitectural design. \sys enables systematic exploration of this space, uncovering subtle vulnerabilities that are difficult to detect using existing approaches.

% \section{Case Study}\label{sec:case}
% \input{Sections/case}

% \section{Discussion}\label{sec:discuss}
% \input{Sections/discuss}

 \section{Related Work}\label{sec:relw}
 \noindent \textbf{Analysis Frameworks for Detecting Side-Channels.}
A large body of prior work leverages program and binary analysis to detect cache side-channel vulnerabilities. These methods usually depend on symbolic execution, abstract interpretation, or fuzzing to traverse program paths. %In addition, they either employ abstract leakage models and/or rely on execution on actual hardware or instrumented environments to monitor leakage behavior.

Across existing solutions, the general workflow is similar: sensitive inputs are modeled, program paths are explored, and secret-dependent memory accesses are identified using a leakage model. The key differentiator lies in how the underlying hardware behavior is captured—either through abstraction or direct observation.

CacheD~\cite{wang2017cached} uses symbolic execution to track secret-dependent memory accesses in binaries. CacheAudit~\cite{doychev2015cacheaudit} statically computes possible cache states and provides upper bounds on information leakage. CaSym~\cite{brotzman2019casym} introduces optimistic and pessimistic abstract cache models and performs analysis at the IR level across multiple execution paths. SpecuSym~\cite{guo2020specusym} extends symbolic execution to model speculative execution effects, while Spectector~\cite{guarnieri2020spectector} analyzes memory accesses and control flow under branch misprediction.

Despite their effectiveness, a common limitation across these frameworks is the \emph{simplified modeling of microarchitecture}. Most approaches rely on abstract cache models or fixed hardware assumptions, which fail to capture subtle but critical effects such as replacement policies, associativity, and cross-level cache interactions. As demonstrated in our evaluation (Section~\ref{sec:eval}), these factors can significantly influence leakage behavior and lead to missed or mischaracterized vulnerabilities.

Beyond cache side channels, several works have explored analysis techniques for other classes of side channels, including transient execution and physical leakage~\cite{yuan2022automated,ibrahim2022microarchitectural,trippel2022fuzzing,deutsch2023metior,ghaniyoun2025microsampler,jauch2023secure}. While these efforts focus on different threat vectors, they similarly rely on either abstract models or specialized hardware assumptions. In contrast, \sys integrates binary analysis with a \emph{detailed, parameterizable microarchitecture model}, enabling systematic exploration of how hardware design choices affect leakage. Although our current implementation focuses on cache side channels and in-order execution, the framework can be extended to more complex microarchitectural features (e.g., speculative or out-of-order execution), which we leave for future work.

Another relevant line of work examines the usability and generality of side-channel analysis tools~\cite{geimer2023systematic,jancar2022they}. Jancar \textit{et al.}~\cite{jancar2022they} study how developers reason about microarchitectural security and highlight the tradeoff between usability and strong guarantees. Geimer \textit{et al.}~\cite{geimer2023systematic} further analyze design tradeoffs across tools and provide recommendations for improving flexibility and adoption. Our design explicitly follows these insights by balancing accuracy (through detailed modeling) with flexibility (through configurable analysis) and by providing an extensible, open-source framework.

\vspace{3pt}
\noindent \textbf{Hardware Techniques to Mitigate Side-Channels.}
A complementary line of work focuses on hardware mechanisms to mitigate side-channel attacks~\cite{ojha2021timecache,luo2023autocat,yin2025vericache}. These approaches aim to eliminate or obfuscate leakage at the architectural level.
For example, PhantomCache~\cite{tan2020phantomcache} randomizes placement within a fixed mapping range. Although effective against certain attacks, these approaches require hardware support and may remain vulnerable to timing-based attacks.
Cache partitioning techniques isolate cache resources across processes to prevent interference. Systems such as HybCache~\cite{dessouky2020hybcache} provide flexible partitioning but may incur efficiency and scalability challenges, particularly for large cache hierarchies.

In contrast to hardware-centric defenses, \sys focuses on \emph{software level vulnerability analysis}. By leveraging a detailed microarchitectural model, \sys can evaluate how existing or proposed hardware defenses impact leakage behavior. %This enables a unified hardware–software co-design workflow, where developers can systematically assess security tradeoffs across both domains.

\section{Conclusions}\label{sec:conc}

This paper presents a \textit{microarchitecture-aware} binary analysis framework for the accurate detection of cache side-channel vulnerabilities. By combining systematic program path exploration with detailed microarchitectural simulation, \sys captures fine-grained cache behaviors and enables precise identification of leakage scenarios.

Our work advances the state of the art in two key ways. First, it enables systematic analysis of how low-level microarchitectural features influence cache side channels, providing a more accurate and configuration-aware vulnerability assessment. Second, it introduces a practical framework for integrating detailed, parameterizable microarchitectural models into binary analysis workflows, bridging the gap between abstract analysis and hardware-driven approaches.

Our evaluation demonstrates that vulnerability profiles vary significantly across both applications and microarchitectural configurations, highlighting the complex interplay between software behavior and hardware design. 

These findings underscore the need for microarchitecture-aware analysis when evaluating software security. By enabling systematic exploration of hardware–software interactions, \sys provides a foundation for more informed mitigation strategies and hardware–software co-design.

%We release \sys as open source and plan to extend it to support additional microarchitectural features and broader classes of side channels.

\section*{Acknowledgment}
This work was supported in part by NSF awards \#2303115 and \#2312089. 
% \textcolor{red}{The authors would like to thank the National Science Foundation (NSF) for their financial support.} 
% At its core, \sys integrates a Secure Hardware Module (\shm) and a Secure Software Task (\sst) that together provide dynamic policy enforcement, secure interrupt handling, and verifiable context switching. This architecture supports safe, on-the-fly policy updates while maintaining minimal area ($<$8\%), low power ($<$2\%), and microsecond-level latency overheads on FPGA-based platforms.

% By combining hardware-backed integrity with flexible software control, \sys ensures confidentiality, integrity, and availability for critical I/O operations without compromising real-time performance. As embedded devices evolve toward shared and autonomous operation, \sys establishes a practical foundation for secure, adaptive, and multi-tenant execution in future real-time systems.

\bibliographystyle{plain}
\bibliography{references}

\end{document}